\documentclass[11pt]{article}

\usepackage[final]{acl}
\usepackage{times}
\usepackage{latexsym}
\usepackage{algorithm}
\usepackage{tikz}
\usepackage{array} 
\usepackage{amsmath}
\usepackage{amsfonts}
\usepackage{tabularx}
\usepackage{placeins}
\usepackage{multirow}
\usepackage{makecell}
 
\usepackage[T1]{fontenc}

\usepackage[utf8]{inputenc}
\usepackage{caption}
\usepackage{microtype}
\newcommand{\ignore}[1]{}
\usepackage{inconsolata}
\usepackage{tcolorbox}
\tcbuselibrary{skins, breakable}
\colorlet{grey}{gray}

\usepackage{graphicx}
\newtcolorbox{promptbox}[1][]{
  colback=gray!10,
  colframe=gray!60,
  arc=6pt,
  boxrule=0.6pt,
  left=8pt,
  right=8pt,
  top=6pt,
  bottom=6pt,
  width=0.95\linewidth,
  #1
}
\usepackage{float}
\usepackage{graphicx}
\usepackage{eso-pic}
\title{RevLLM: Training LLMs as Judges for Web-Scale Search Relevance}

\author{
  \textbf{Zhaoqiong Huang}\textsuperscript{*} \quad \textbf{Shenyang Huang} \quad \textbf{Xiaodi Sun} \quad
  \textbf{Izzie Lau} \quad \textbf{Arpita Das}\\
  \textbf{Thomas Reeves} \quad  
  \textbf{Michelle Chang} \quad \textbf{Dongrong Xu} \quad \textbf{Xiaolong Huang} \quad
  \textbf{Siyue Huang} \\ \textbf{Zhaotai Pan} \quad 
  \textbf{Shijie Zhou} \quad
  \textbf{Ming Li} \quad \textbf{Anbang Hu} \quad
  \textbf{Ethan C. Chau} \quad \textbf{Jingwen Lu} \\[4pt]
  \textbf{Microsoft AI}
}

\begin{document}

\AddToShipoutPictureFG*{%
  \AtPageUpperLeft{%
    \put(\LenToUnit{1in},\LenToUnit{-0.9in}){%
      \includegraphics[height=1.82cm]{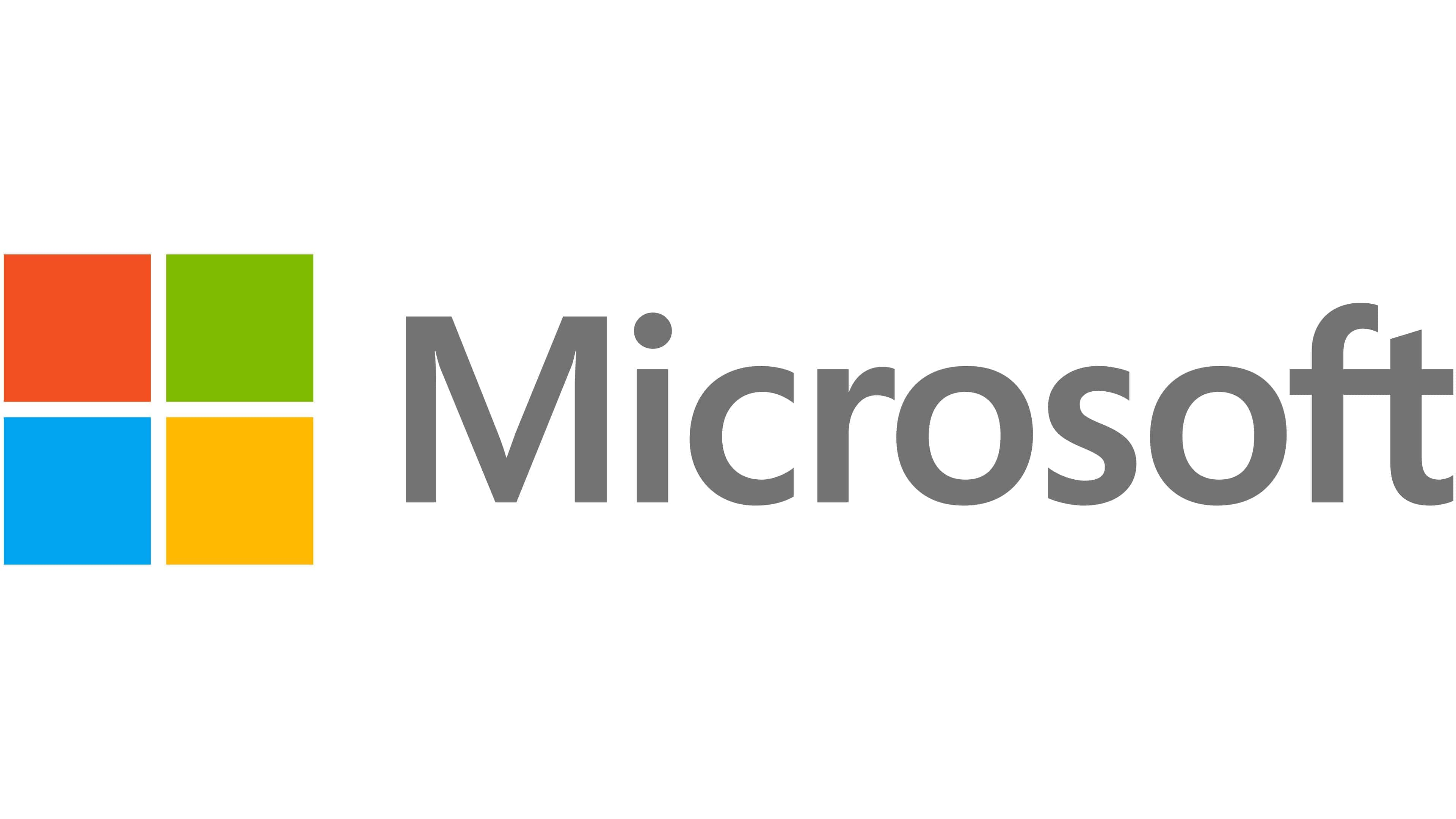}%
    }%
  }%
}
\maketitle
{\def\thefootnote{*}%
 \footnotetext{Corresponding author: \href{mailto:zhaohuang@microsoft.com}{\texttt{zhaohuang@microsoft.com}}}}
\begin{abstract}
Accurately estimating query-document relevance is fundamental to delivering high-quality search experiences. In this work, we systematically investigate how to build reliable LLM-based relevance judges for web-scale search, addressing key industrial challenges such as noisy supervision, heterogeneous content, uneven data coverage, stringent inference latency requirements, and the high cost of human annotation. We introduce RevLLM, an LLM-based relevance judge trained via a two-stage curriculum learning process that progresses from large-scale LLM-generated supervision to challenging human-annotated samples guided by established relevance judgment guidelines. We further study prompt design and training strategies, and provide practical insights into building and deploying LLM-based judges at industrial scale. Extensive experiments and in-production analyses show that RevLLM consistently improves relevance accuracy, stability, and discriminative power, achieving significant gains over widely used baselines, including encoder-based models, frontier APIs, and vanilla SFT LLMs.
\end{abstract}

\section{Introduction}
Modeling the relevance between queries and documents with high fidelity is essential for modern search systems \cite{sanderson2005information,liu2009learning}.
In industrial settings, however, building a reliable relevance judge at web scale presents several tightly coupled challenges. Human annotation is costly, slow to scale, and often exhibits substantial variance across query types and annotators \cite{snow2008cheap,davani2022dealing}. Meanwhile, LLM-based judges provide a promising alternative, but their effectiveness in production relevance assessment is constrained by noisy supervision, heterogeneous and incomplete search contents, and stringent latency requirements. Modern search systems also require a reliable metric for continuous, day-to-day monitoring of fine-grained relevance quality, for which online A/B testing is not a direct or efficient validation mechanism due to long iteration cycles and confounding factors \cite{kohavi2013online,larsen2024statistical}. These challenges motivate the need for a unified approach to train and operate LLMs as reliable, scalable, and production-ready relevance judges.

In this paper, we present \textbf{RevLLM}, a production-oriented framework for training LLMs as relevance judges for web-scale search. Rather than treating relevance judgment as a conventional text classification problem, RevLLM jointly addresses the key requirements of industrial relevance assessment: scalable yet high-quality supervision, robustness to heterogeneous production features, and efficient inference under stringent latency constraints. RevLLM serves as critical search infrastructure by generating high-quality relevance labels for downstream ranking models and providing a stable, automated metric for continuous search-quality monitoring.

Our contributions are four-fold:
(1) We develop a \textbf{two-stage curriculum-based training framework} that reconciles the scalability of LLM-generated supervision with the fidelity of human judgments. The first stage learns from large-scale, filtered LLM-generated labels, while the second stage focuses on difficult samples with high-quality human annotations to progressively align the judge with established relevance guidelines.
(2) We develop a \textbf{robustness-oriented training design} for production relevance judging, combining incremental feature masking (IFM) to improve robustness to incomplete or inconsistent production features and multi-prompt training (MPT) to reduce prompt sensitivity and prompt-induced overfitting \cite{sun2022dynamar}. These components target failure modes that arise specifically when relevance judges operate over heterogeneous web-search inputs.
(3) We introduce \textbf{CoT-augmented training with single-token inference}, separating rich reasoning during training from efficient prediction at inference time. This design enables the model to better internalize relevance guidelines while satisfying the latency constraints of production relevance assessment.
(4) Beyond model construction, we provide a \textbf{systematic empirical study of LLM-based relevance judging}, covering prompt design strategies (rephrasing, reframing, and scoring-flip), robustness, stability, and discriminability, and analyze their implications for production deployment.

Extensive experiments and in-production analyses demonstrate that RevLLM consistently outperforms strong encoder-based models, frontier APIs, and vanilla SFT LLMs across ranking, classification, and correlation metrics. Furthermore, RevLLM provides significantly stronger discriminability and stable relevance judgments while supporting substantially higher inference throughput than frontier API-based judging. Together, these results demonstrate that effective LLM relevance judging requires not only a capable backbone, but also a coordinated training and evaluation framework designed around the constraints of real-world search systems.

\section{Related Work} 
\textbf{Relevance Modeling.} Relevance modeling aims to estimate the semantic relevance between queries and documents. 
Transformer-based encoder models are a popular approach in this area. 
Cross-encoders jointly encode query-document (Q-D) pairs and achieve strong relevance estimation through full interaction, at the cost of high computational complexity \cite{nogueira2019passage,wang2024utilizing,puthenputhussery2025large}, while dual-encoders independently encode queries and documents for efficient large-scale retrieval but sacrifice fine-grained interaction signals \cite{karpukhin2020dense,ni2022large,menon2022defense}. More recently, decoder-based LLMs have introduced a new paradigm by framing relevance modeling as a natural language task, where Q-D pairs are processed via prompt-based formulations and relevance is inferred through generative decoding, enabling better handling of complex semantic relationships \cite{upadhyay2024large,yan2024consolidating,thomas2024large,dewan2025llm,rahmani2025judging,wang2025llm}.

\textbf{LLM Adaptation and Alignment.} 
LLMs are commonly adapted to downstream tasks through post-training and alignment strategies that modify pretrained representations using task- or preference-specific supervision. Supervised fine-tuning (SFT) is the most widely adopted approach \cite{wei2021finetuned}, directly optimizing models on labeled data to align predictions with target outputs. Reinforcement learning (RL) \cite{christiano2017deep,ziegler2019fine,ouyang2022training} further extends this framework by optimizing reward-based objectives, and is often used to improve preference alignment, consistency, or output quality, with commonly used methods including PPO \cite{schulman2017proximal}, DPO \cite{rafailov2023direct}, SimPO \cite{meng2024simpo}, and AlphaPO \cite{gupta2025alphapo}. These strategies differ in supervision and objectives, leading to trade-offs in calibration, scalability, and generalization. 


\section{Methodology}
\subsection{Problem Definition}
\label{sec:problem statememt}
Search relevance is a measure of how well a given document $d$ addresses a user query $q$. For each Q-D pair $(q, d)$, we consider its relevance on a six-point scale. Formally, our task is to learn a mapping
\begin{equation}
    f: (q, d) \rightarrow y,\quad y\in \{0,1,2,3,4,5\}
\end{equation}
to assign a relevance score to each Q-D pair.

\begin{figure}[h]
  \centering
  \includegraphics[width=\linewidth]{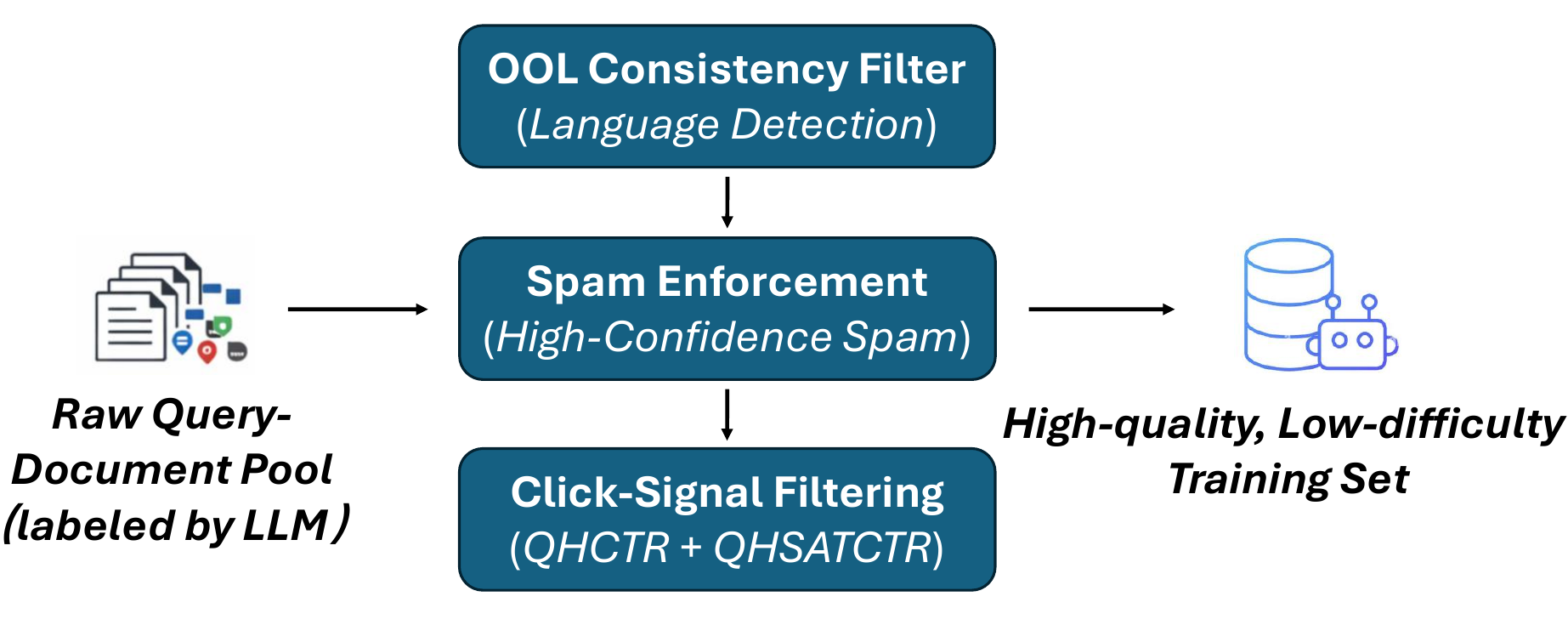}
  \caption{Data filtering pipeline.}
  \label{tab:data_sampling}
\end{figure}
\label{sec:data_filtering}

\begin{figure*}[h]
  \centering
  \includegraphics[width=1\linewidth]{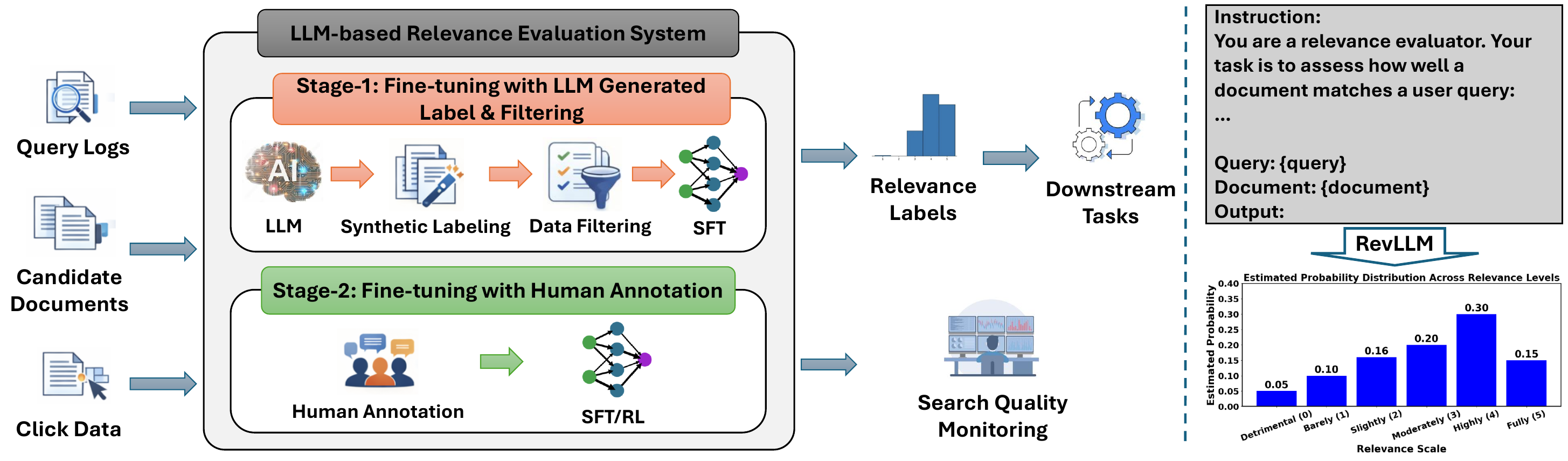}
  \caption{Overview of the LLM-based relevance judgment system. Left: the two-stage training framework. Right: RevLLM-based instruction-conditioned inference for relevance scoring.} 

\label{RevLLM}
\end{figure*}

\subsection{Data Processing}
\label{data}

We construct input features from heterogeneous Q-D signals. Query-side features include query text, timestamp, user location, language, and region settings. Document-side features include document title, snippet, full content, image metadata, document age, and historical queries leading to clicks (see Appendix \ref{appendix:feature}).

Following a curriculum learning paradigm, we apply a multi-stage data processing pipeline for training data construction, as illustrated in Fig. \ref{tab:data_sampling}. We first remove instances that have high relevance scores but are flagged as out-of-language (OOL) by a language detection model. Second, documents identified as spam by a dedicated spam detection model are assigned a label of $0$. 
Data quality is further refined using user interaction signals, including query–host click-through rate (QHCTR) and query–host satisfactory click-through rate (QHSATCTR). Thresholds over these signals are optimized via grid search to maximize precision on a validation set. Samples with consistent signals and high-confidence labels after filtering are treated as \textit{easy samples}, whereas cases with ambiguous relevance signals, conflicting evidence, or lower-confidence labels are regarded as \textit{hard samples}. The remaining clean and easy samples are used for stage-1 training, while the harder cases are sent for human annotation. In stage-2, we collect 2–3 independent human labels per Q-D pair and retain only majority-agreed samples for fine-tuning.

To improve robustness, we further augment document-side features by using GPT-based controlled rewrites (e.g., paraphrasing and mild reordering) of titles and snippets, preserving semantics while increasing surface-form diversity.

\subsection{Stage-wise Training}
We fine‑tune LLMs to predict Q-D relevance using a two‑stage supervised curriculum learning approach. In the first stage, the model undergoes SFT on large‑scale LLM‑labeled Q-D pairs, allowing it to acquire task‑specific patterns from low-difficulty, high‑coverage examples. In stage-2, the model progresses to harder cases with higher‑quality human annotations, enabling it to refine alignment with expert judgments and improve accuracy. The framework of RevLLM is shown in Fig. \ref{RevLLM}. We adopt standard LLM fine-tuning practices. We incorporate structured features into the model input via prompt construction. Both query-side and document-side features are injected into natural language templates, enabling the model to jointly reason over heterogeneous signals. 

\subsubsection{Multi-prompt Training (MPT)}
Prompt design is critical for aligning the fine-tuned model with the scoring guideline. To improve robustness and mitigate prompt‑related overfitting, we adopt a MPT setup in which each Q-D pair is coupled with several prompt variants. To systematically strengthen model robustness, we develop three prompting strategies — \textbf{rephrasing}, \textbf{reframing}, and \textbf{scoring-flip} — each targeting a distinct aspect of robustness. Examples of different prompting strategies are illustrated in Appendix~\ref{appendix:prompt_strategy}.

Rephrased prompts express the relevance judgment task using semantically equivalent instructions while preserving identical scoring criteria. This allows us to assess whether the model can generalize beyond a single phrasing and avoid the memorization of specific linguistic templates.

Reframed prompts modify how evidence for relevance is elicited, encouraging the model to reason from either positive (e.g., strengths of relevance) or negative (e.g., deficiencies or mismatches) perspectives. This design probes prompt-related hallucinations, in which the model systematically overestimates or underestimates relevance when the prompt framing includes positive or negative biases. Exposing the same sample to both framings during training ensures that such biases can be mitigated.

Scoring-flip prompts invert the ordinal interpretation of the relevance scale by reversing the $0$–$5$ scores, with labels flipped accordingly. This setup evaluates whether the model adheres to the specified scoring rubric rather than relying on superficial lexical co-occurrence signals. By presenting both forward and reversed scoring schemes, scoring-flip reinforces the model’s ability to internalize the semantic meaning of relevance scores.

\subsubsection{Incremental Feature Masking (IFM)}
To further improve robustness and prevent overfitting, we apply IFM during fine-tuning by randomly masking an incremental subset of structured features. While IFM is conceptually similar to Dropout, it targets feature-level missingness and instability commonly observed in industrial search systems rather than neuron-level regularization. This encourages the model to rely on diverse and complementary signals while simulating real-world scenarios where features may be missing or unstable. Instead of using a fixed masking ratio, our strategy progressively reduces the available information during training, forcing the model to adapt to increasing sparsity and improving robustness to feature sparsity and distribution shift.

\subsubsection{Chain-of-Thought Augmented Training}
To further improve model capability, we introduce CoT supervision during training. Specifically, we leverage GPT-5 to generate CoT rationales conditioned on ground-truth labels and detailed relevance judgment guidelines. We then construct a hybrid training set containing both CoT-augmented samples and standard single-token prediction samples, enabling the model to learn richer reasoning patterns while remaining aligned with the original task formulation. Notably, CoT is only used during training; at inference time, the model still performs efficient single-token prediction, preserving high throughput and scalability for large-scale production deployment while retaining the benefits of CoT-augmented training.

\subsection{Post-processing}
RevLLM directly produces discrete relevance labels from $\{0,1,2,3,4,5\}$ with log probabilities. To increase granularity, we convert the discrete labels to a relevance score between $-25$ and $100$ via probability-weighted aggregation, with the formula provided in Appendix~\ref{subsec:postprocessing}. 



\section{Experiments and Results}
\subsection{Baselines}
Our baselines include three categories. \textbf{Encoder-based models}: we fine-tune representative pretrained transformer encoders, including \textit{Roberta-large} \cite{liu2019roberta}, \textit{DeBERTa-v3-large} \cite{he2020deberta}, \textit{XLM-R} \cite{conneau2020unsupervised}, and \textit{ModernBERT-large} \cite{warner2025smarter}, for the search relevance task. \textbf{Frontier APIs}: we evaluate frontier LLMs via prompting, including \textit{GPT-5.4} \footnote{https://developers.openai.com/api/docs/models/gpt-5.4} and \textit{DeepSeek-V3.2} \footnote{https://deepinfra.com/deepseek-ai/DeepSeek-V3.2/api}. \textbf{Decoder-based LLMs}: we test several decoder-only models, including dense model \textit{DeepSeek-R1-Distill-Qwen-7B} and MoE variants such as \textit{Gemma-4-26B-A4B} and \textit{Qwen3-30B-A3B}, with vanilla SFT as a baseline.
\subsection{Metrics}
Following production requirements, we consider point-wise accuracy (PointACC) and pair-wise accuracy (PairACC) as the \textbf{primary metrics}, as the system is expected to provide accurate relevance labels while preserve relative ranking quality. We additionally report macro F1 (MF1), weighted F1 (WF1), and Spearman correlation (Spearman) to provide complementary evaluations of performance (see Appendix~\ref{appendix:metrics_definition}).
\subsection{Datasets and Setup}



Following the data processing procedure described in Sec. \ref{data}, stage-1 training uses $235$K filtered samples, while stage-2 training uses $14.8$K high-quality human-annotated hard samples. 
Evaluation is conducted on a curated $10$K human-annotated set covering diverse search scenarios and user dissatisfaction signals, where each sample is labeled by $5$–$10$ annotators and only high-agreement annotations are retained. Additional details on the dataset composition, label distribution, query/document diversity, and cross-split deduplication are provided in Appendix~\ref{app:dataset_details}.

We perform full-parameter SFT for both encoder- and decoder-based models. More training details are provided in Appendix \ref{appendix:train_details}. 
For a fair comparison, we apply the same post-processing logic to both encoder- and decoder-based models, and evaluate all SFT LLMs using the same  prompt.

\begin{table*}[t]
\centering
\small
\begin{tabular}{llccccc} 
\hline
\textbf{Model}& \textbf{Method} & \textbf{PointACC} & \textbf{PairACC}  & \textbf{MF1} &\textbf{WF1} & \textbf{Spearman} \\
\hline
\multicolumn{7}{l}{\textbf{\textit{Encoder-based models:}}}   \\
Roberta-large&SFT & 44.68\%  & 63.37\%  &44.07\%&45.64\% & 0.59\\
XLM-R &SFT & 45.23\%  &64.76\%  &42.76\% &45.61\%&0.61 \\
DeBERTa-v3-large &SFT & 47.42\% &66.42\%   &45.34\%&47.63\% &0.64\\
ModernBERT-large&SFT &  47.60\% & 65.82\%  &46.53\% &48.08\%& 0.63\\
\hline
\multicolumn{7}{l}{\textbf{\textit{API models:}}}  \\
{DeepSeek-V3.2} &  &51.62\%    & 60.95\%  &27.06\%& 33.75\%& 0.59\\
{GPT-5.4} & &  49.08\%  & 66.18\%   &37.09\%& 42.73\%&0.66\\
\hline
\multicolumn{7}{l}{\textbf{\textit{Decoder-based models:}}}  \\
\multirow{2}{*}{\makecell{DeepSeek-R1-Distill\\-Qwen-7B}}& SFT Baseline &46.33\%  &66.39\% &43.37\%& 46.85\%&0.66\\
 &Ours& 52.82\%$^{\dagger}$ & 68.47\%$^{\dagger}$ & 43.55\%$^{\dagger}$& 52.87\%$^{\dagger}$ & 0.67$^{\dagger}$\\ 
\cline{2-7}
\multirow{2}{*}{Gemma-4-26B-A4B} &SFT Baseline &48.45\%   & 67.49\%   &46.03\%&48.33\% &0.66\\
 & Ours & 56.38\%$^{\dagger}$ & 70.24\%$^{\dagger}$ & 49.84\%$^{\dagger}$& 56.62\%$^{\dagger}$&0.68$^{\dagger}$ \\
\cline{2-7} 
\multirow{2}{*}{Qwen3-30B-A3B} &SFT Baseline &49.18\%  &68.27\%    & 45.89\%& 48.88\%&0.66\\
  &{Ours}  & \textbf{ 57.23\% }$^{\dagger}$ & \textbf{71.99\%}$^{\dagger}$ &\textbf{53.02\%}$^{\dagger}$& \textbf{57.47\%}$^{\dagger}$& \textbf{0.72}$^{\dagger}$ \\
\hline
\end{tabular}
\caption{Comparison of different methods. 
$\dagger$ indicates that the improvement of Ours over the GPT-5.4 baseline is statistically significant ($p<0.001$), 
based on paired bootstrap significance tests. 
Detailed $95\%$ confidence intervals and p-values are provided in the Appendix Table \ref{tab:significance_test}.}
\label{tab:main_result}
\end{table*}

\subsection{Main Results}
We compare RevLLM (Ours) with strong encoder-based models, frontier API models, and decoder-based LLMs, as shown in Table~\ref{tab:main_result}. RevLLM consistently achieves the best or competitive performance across all evaluated baselines, demonstrating that the proposed training framework generalizes across both dense and MoE architectures. Compared with encoder-based models, RevLLM achieves substantial improvements across ranking, classification, and correlation metrics, highlighting the benefit of using higher-capacity LLMs for relevance judgment, particularly when richer search features are available. Among API models, GPT‑5.4 performs better, but RevLLM surpasses all API baselines on all metrics, with the improvements being statistically significant. Detailed significance test results are provided in Appendix~\ref{Sec:significance_test}. It is worth noting that, unlike API models that rely on carefully engineered prompts, RevLLM uses simpler and shorter prompts, improving both training and inference throughput while achieving superior performance. Moreover, our approach avoids dependency on commercial APIs, leading to lower inference cost and greater deployment flexibility.

Across the three decoder backbones, RevLLM improves consistently over their corresponding SFT baselines, with the largest gains observed on \textit{Qwen3-30B-A3B}. This consistent improvement demonstrates the effectiveness of our training framework across different model architectures and scales. Taking both effectiveness and inference efficiency into account, we select \textit{Qwen3-30B-A3B} as our production backbone because of its strong overall performance and relatively small number of active parameters. Unless otherwise specified, all subsequent experiments use \textit{Qwen3-30B-A3B}.

\begin{table}[t]
\centering
\resizebox{\columnwidth}{!}{
\small
\setlength{\tabcolsep}{1.05pt}
\begin{tabular}{lccccc}
\hline
\textbf{Strategy} &\textbf{PointACC} & \textbf{PairACC} & \textbf{MF1}&\textbf{WF1}  &\textbf{Spearman}\\
\hline
Rephrasing & 50.23\%  &  68.41\% &  45.84\% &49.74\% &0.66\\
{Scoring-flip}  & 50.54\%  & 68.45\% &45.88\%& 49.72\%& 0.66\\ 
Reframing & \textbf{50.73\%} & \textbf{68.67\%} & \textbf{46.37\%}& \textbf{50.20\%}&\textbf{0.67}\\

\hline
\end{tabular}
}
\caption{Prompting strategy performance comparison.}
\label{tab:prompting}
\end{table}

\subsection{Prompt Design Strategy Comparison}



Using the stage-1 SFT dataset, we perform a systematic study to compare three prompting strategies: rephrasing, reframing, and scoring-flip. All prompts are built from the SEED prompt. The result is shown in Table \ref{tab:prompting}. Among the three multi-prompt strategies, reframing yields the best overall performance across all metrics, demonstrating its effectiveness in mitigating prompt‑induced biases and improving robustness beyond simple rephrasing. Scoring-flip also shows promising results, indicating that the model maintains guideline‑consistent behavior under both forward and reverse scoring rubrics, suggesting that it uses the underlying relevance semantics rather than superficial linguistic cues.

\begin{table}[t]
\centering
\resizebox{\columnwidth}{!}{
\small
\setlength{\tabcolsep}{1.45pt}
\begin{tabular}{lccccc}
\hline
 \textbf{Objective} & \textbf{PointACC} & \textbf{PairACC}&\textbf{MF1}&\textbf{WF1}  &\textbf{Spearman}\\
\hline
SimPO  & 50.38\%  & 67.96\%  & 47.55\% & 51.07\% &0.66\\
AlphaPO  &49.86\%   &67.79\%  & 47.42\%& 50.37\% &0.66  \\
CE & \textbf{52.30\%}  &\textbf{ 69.50\% }  &\textbf{51.53\%}&  \textbf{53.83\%}&\textbf{0.70}\\ 
\hline
\end{tabular}
}
\caption{Comparison of stage-2 objectives.}
\label{tab:objectives}
\end{table}
\subsection{Continual SFT vs. Preference-Based Alignment in Stage-2}
\label{sec:rl}
We compare continual SFT (CE loss) to preference-based alignment (SimPO and AlphaPO) as alternative strategies for stage-2 training. Both methods adopt identical model initialization. The objective functions are given in Appendix \ref{Sec:Objectives}. 
Continual SFT consistently outperforms preference-based objectives, as shown in Table \ref{tab:objectives}. This comparison suggests that, in our setting, relevance judgment is a single-token prediction task rather than open-ended text generation. Accordingly, point-wise supervised loss is better aligned with the prediction objective, while preference-based optimization is more naturally suited for open-ended generation tasks where relative quality judgments are more informative. Thus, we adopt continual SFT as the strategy for stage-2 alignment in our framework.

\subsection{Additional Results}
Additional results are deferred to Appendix~\ref{appendix:additional_results}. In particular, we evaluate RevLLM on the LLMJudge benchmark to assess its generalization and transferability beyond the production data distribution.

\subsection{In-production Analysis}
RevLLM is integrated into the production search pipeline for internal relevance-data stamping and automated search-quality monitoring, rather than directly serving end-user traffic. Its production traffic primarily consists of Q-D pairs evaluated for relevance to support downstream ranking-model training and daily search-quality monitoring. Accordingly, production validation focuses on relevance-assessment reliability rather than online user engagement. We therefore evaluate RevLLM along two production-critical dimensions: \textbf{response stability} and \textbf{discriminability}, which determine the reliability and sensitivity of relevance judgment system. Further deployment details are provided in Appendix~\ref{appendix:inference_acceleration}.


\textbf{Stability.}
A stable Q-D relevance judge should generate scores with minimal random errors. We estimate the relevance of Q-D pairs in our evaluation set twice, using the same configurations, and then measure Pearson's correlation, Spearman's rank-correlation, and mean squared error (MSE) between the two relevance score arrays. As shown in Table \ref{tab:stability}, RevLLM shows better stability than GPT-5.4 across all evaluated stability measures.

\begin{figure}
    \centering
    \includegraphics[width=1\linewidth]{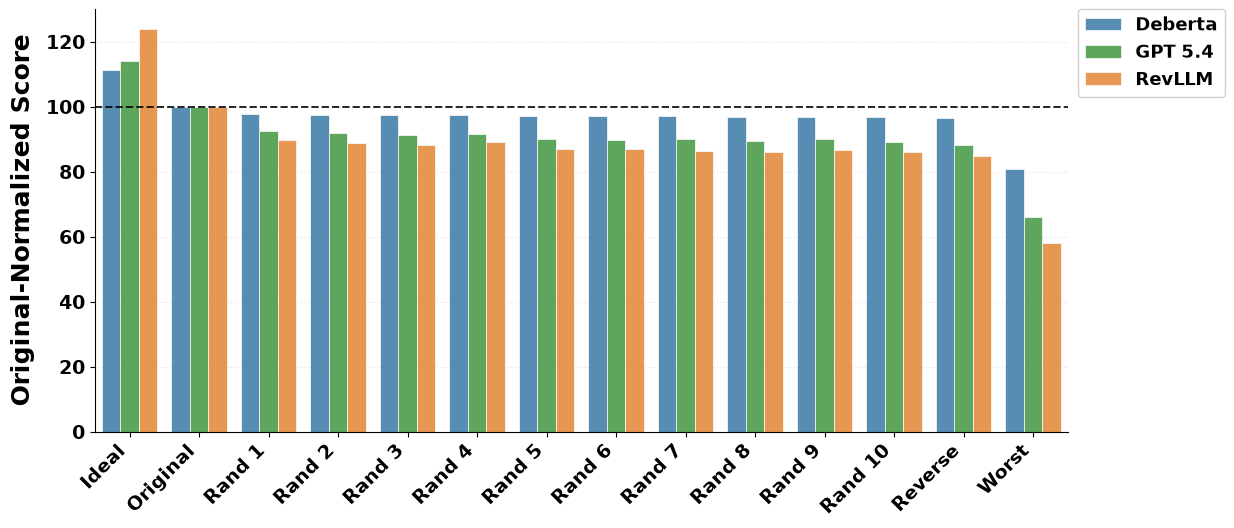}
    \caption{Response discriminability comparison.}
    \label{fig:separability}
\end{figure}

\textbf{Discriminability.}
We measure the discriminability of a relevance scoring scheme based on its alignment with real web search ranking of documents. For a set of $10$K queries, we scrape the top $10$ documents returned by a search engine and estimate all Q-D relevance scores; for each query, we compute an overall query-level score for its top $10$ documents by taking the weighted average of Q-D scores (\(w_i = 2^{-k+1}, k=1,2,...,10\)) such that higher-ranked documents receive more weight. To assess the discriminability of our relevance scores, we evaluate five types of ranking: \textit{Original}, \textit{Reverse}, \textit{Ideal} (perfect score-ranking alignment), \textit{Worst} (perfect score-ranking misalignment), and \textit{Random}. Query-level scores are normalized against \textit{Original}, which is set to $100$. As shown in Fig. \ref{fig:separability}, RevLLM shows lower scores for all \textit{Random} rankings as well as \textit{Reverse} and \textit{Worst} rankings, indicating better discriminative power of Q-D relevance assessment. To quantitatively measure this discriminability, we compute the average score gap between the \textit{Original} ranking and all degraded rankings (\textit{Rand1--Rand10}, \textit{Reverse}, and \textit{Worst}), where a larger gap indicates stronger sensitivity to ranking quality degradation. RevLLM achieves an average gap of $15.21$, compared with $11.75$ for GPT-5.4 and $4.24$ for DeBERTa-v3-large (See Appendix Table \ref{tab:original_normalized_results}), demonstrating the strongest score separation among the compared methods. Additional statistical results are provided in the Appendix \ref{sec:Discriminability}.

\begin{table}
\small
    \centering
    \begin{tabular}{lccc}
    \hline
         \textbf{Setting}&  \textbf{Pearson}&  \textbf{Spearman} &\textbf{MSE}\\
    \hline
         GPT-5.4&  0.9726&  0.9750 
         &7.1102\\ 
         RevLLM &  \textbf{1.0000}&  \textbf{1.0000} &\textbf{0.0314}\\
    \hline
    \end{tabular}
\caption{Response stability comparison.}
\label{tab:stability}
\end{table}

\section{Conclusions}
We present a scalable framework for training LLMs as relevance judges using a two-stage curriculum learning paradigm that integrates large-scale synthetic supervision with high-quality human-aligned fine-tuning. 
The approach incorporates IFM and MPT to enhance robustness, making the model more suitable for production use. Experiments and in-production analysis show that stage-wise training, prompt diversity, and CoT augmentation are important to judgment quality, stability, and discriminability. 
While developed for search relevance, our proposed training strategy is data-agnostic and can be generalized to other domains, such as recommendation, advertisement relevance, and content moderation, providing practical guidance for deploying LLM-as-judge systems in real-world environments.
\section{Limitations}
While RevLLM demonstrates strong effectiveness as an LLM-based relevance judge in industrial search systems, several limitations remain. First, although our two-stage curriculum learning framework and robustness strategies (e.g., IFM and MPT) improve performance under noisy and heterogeneous supervision, the overall system still depends on the quality, coverage, and potential biases of LLM-generated and human-annotated label, which may not fully capture long-tail or rapidly evolving Q-D distributions. 

Second, by design, our model is optimized to align with LLM-as-judge for Q–D relevance judgement within the target domain. As such, our primary objective is to maximize in-domain performance, and the model’s capability on general knowledge tasks is not explicitly optimized or evaluated. This may introduce risks such as catastrophic forgetting on broader knowledge, which is not studied in this work. 


Third, for stage-2 training, the choice of optimization objective is primarily driven by empirical performance under our evaluation metrics and experimental setup. Our conclusions are therefore limited to the objectives explored in this work and should not be interpreted as suggesting that SFT is generally superior to RL. In future work, we plan to further explore on-policy RL methods under our setting, as well as leverage rubric-based reward modeling to more directly optimize model behavior toward fine-grained relevance criteria.



\bibliography{custom}

\appendix
\label{sec:appendix}

\section{Examples of Features}
\label{appendix:feature}
Tables \ref{tab:query_feature} and \ref{tab:doc_feature} present synthetic examples of query-level features and document-level features we use for Q-D relevance estimation.
\begin{table}[htbp]
\small
\centering
\begin{tabular}{ll}
\hline
\textbf{Description} & \textbf{Example} \\
\hline
Query text & how to run fast \\
Query date time & 2026-02-10 12:45 AM \\
User location & Astro City \\
User language & en \\
User region & US \\
\hline
\end{tabular}
\caption{Query-level input features.}
\label{tab:query_feature}
\end{table}

\begin{table}[htbp]
\small
\centering
\begin{tabularx}{0.9\columnwidth}{@{}
  >{\hsize=0.4\hsize\raggedright\arraybackslash}X
  >{\hsize=0.6\hsize\raggedright\arraybackslash}X
@{}}
\hline
\textbf{Description} & \textbf{Example} \\
\hline
URL & \url{https://fake-url.com/} \\
Document title & Running fast \\
Document snippet & Running fast is about combining efficient form, smart training, and consistent practice ... \\
Full content & \ldots \\
Image metadata & \ldots \\
Last update date & 2026-02-09 12:00 AM \\
Queries leading to URL clicks & running fast; run fast; running training; flash \\
\hline
\end{tabularx}
\caption{Document-level input features.}
\label{tab:doc_feature}
\end{table}

\section{Prompting Strategy Examples}
\label{appendix:prompt_strategy}

The following examples illustrate how different prompting strategies are derived from a common SEED prompt. These prompts are fake examples provided solely for methodological illustration. 

\subsection{SEED Prompt}
The SEED prompt defines the base relevance judgment task by instructing the model to act as a relevance judge and assign a multi-level relevance score based on the Q-D pair.
\begin{tcolorbox}[colback=grey!5, colframe=grey!50, 
coltitle=white,
fonttitle=\bfseries\small,
title=SEED prompt,
arc=4pt, boxrule=0.6pt, left=6pt, right=6pt, top=4pt, bottom=4pt]
\small
You are a relevance judge responsible for evaluating how well a document satisfies a user’s search intent.

Given a query and a document, analyze the content and assign a relevance score on a 6-point scale:

\begin{itemize}
\item 5 – Fully relevant
\item 4 – Highly relevant
\item 3 – Moderately relevant
\item 2 – Slightly relevant
\item 1 – Barely relevant
\item 0 – Detrimental 
\end{itemize}

Query: \{query\}

Document: \{document\}

Provide the final relevance score.
\end{tcolorbox}
\subsection{Rephrased Prompt}
Rephrased prompts preserve the same relevance criteria as the SEED prompt while varying surface wording and instruction style.

\begin{tcolorbox}[colback=grey!5, colframe=grey!50,
coltitle=white,
fonttitle=\bfseries\small,
title=Rephrased prompt,
arc=4pt, boxrule=0.6pt, left=6pt, right=6pt, top=4pt, bottom=4pt]
\small
You act as an expert search relevance evaluator.

Your task is to determine how effectively a document addresses the information need expressed by a user query. Carefully compare the semantic intent of the query with the content of the document and assign a relevance score using the following scale:

\begin{itemize}
\item 5 – Fully relevant
\item 4 – Highly relevant
\item 3 – Moderately relevant
\item 2 – Slightly relevant
\item 1 – Barely relevant
\item 0 – Detrimental 
\end{itemize}

Query: \{query\}

Document: \{document\}

Return only the final relevance score.
\end{tcolorbox}

\subsection{Reframed Prompts}
Reframed prompts are instantiated in two forms, emphasizing either positive or negative relevance evidence, in order to probe how different reasoning framings affect judgment quality and stability.

Positive framing prompts guide the model to reason primarily about supporting evidence, explicitly emphasizing aspects of the document that match the query intent.

\begin{tcolorbox}[colback=grey!5, colframe=grey!50, 
coltitle=white,
fonttitle=\bfseries\small,
title=Reframed prompt: positive evidence,
arc=4pt, boxrule=0.6pt, left=6pt, right=6pt, top=4pt, bottom=4pt]
\small
You are a relevance judge assessing the strengths of alignment between a document and a user query.

Focus on identifying evidence that supports relevance, such as strong topical alignment, clear intent satisfaction, or useful matching information.

Assign a relevance score using the following scale:

\begin{itemize}
\item 5 – Fully relevant
\item 4 – Highly relevant
\item 3 – Moderately relevant
\item 2 – Slightly relevant
\item 1 – Barely relevant
\item 0 – Detrimental 
\end{itemize}

Query: \{query\}

Document: \{document\}

Provide the final relevance score.
\end{tcolorbox}
Negative framing prompts encourage the model to reason from the opposite direction, focusing on missing, insufficient, or mismatched information between the query and the document.

\begin{tcolorbox}[colback=grey!5, colframe=grey!50,
coltitle=white,
fonttitle=\bfseries\small,
title=Reframed prompt: negative evidence,
arc=4pt, boxrule=0.6pt, left=6pt, right=6pt, top=4pt, bottom=4pt]
\small
You are a relevance judge assessing potential mismatches between a document and a user query.

Focus on identifying missing information, inconsistencies, or intent misalignment that may reduce relevance.

Assign a relevance score using the following scale:

\begin{itemize}
\item 5 – Fully relevant
\item 4 – Highly relevant
\item 3 – Moderately relevant
\item 2 – Slightly relevant
\item 1 – Barely relevant
\item 0 – Detrimental 
\end{itemize}

Query: \{query\}

Document: \{document\}

Provide the final relevance score.
\end{tcolorbox}

\subsection{Scoring-flip Prompt}
Scoring-flip prompt inverts the ordinal interpretation of the relevance scale while keeping the relevance criteria identical with the SEED prompt. Specifically, 
the ordinal interpretation of the relevance scale is inverted by switching from the standard $0-5$ scale (low $\rightarrow$ high relevance) to a reversed $0-5$ scale (high $\rightarrow$ low relevance). During training, the corresponding labels are flipped accordingly to maintain consistency with the relevance judgment guideline. 

\begin{tcolorbox}[colback=grey!5, colframe=grey!50,
coltitle=white,
fonttitle=\bfseries\small,
title=Scoring-flip prompt,
arc=4pt, boxrule=0.6pt, left=6pt, right=6pt, top=4pt, bottom=4pt]
\small
You are a relevance judge responsible for evaluating how well a document satisfies a user’s search intent.

Given a query and a document, analyze the content and assign a relevance score on a 6-point scale:

\begin{itemize}
\item 0 – Fully relevant
\item 1 – Highly relevant
\item 2 – Moderately relevant
\item 3 – Slightly relevant
\item 4 – Barely relevant
\item 5 – Detrimental 
\end{itemize}

Query: \{query\}

Document: \{document\}

Provide the final relevance score.
\end{tcolorbox}

\section{Post-processing Formula}
\label{subsec:postprocessing}
Given the predicted log-probabilities over relevance labels, we compute the predicted score as
\begin{equation}
\hat{y} = \alpha \Big{[} \sum_{c \in \mathcal{C}} c \cdot \frac{\exp(\ell_c)}{\sum_{j \in \mathcal{C}}\exp(\ell_j)}-1\Big{]},
\end{equation}
where $\ell_c$ denotes the predicted log-probability of label $c$, $\mathcal{C}=\{0,1,2,3,4,5\}$ is the valid label set, and $\alpha=25$ is a scaling factor that maps the score into a continuous range of $[-25,100]$.
This post-processing yields a continuous predicted relevance score that preserves ordinal structure while providing higher resolution for downstream ranking supervision.





\section{Metrics Definition}
\label{appendix:metrics_definition}
\subsection{Point-wise Accuracy (PointACC)}

PointACC measures whether the predicted relevance score $\hat{y}_i$ (after post-processing) for a Q-D pair falls within the score interval corresponding to its ground-truth relevance label $y_i$:
\begin{equation}
\mathrm{PointACC} = \frac{1}{N} \sum_{i=1}^{N}
\mathbb{I}\bigl( \tilde{y}_i = y_i \bigr),
\end{equation}
where $\tilde{y}_i = \mathcal{F}(\hat{y}_i)$ denotes the mapped label on a 6-point relevance scale, as described in Table \ref{tab:mapping}, $N$ denotes the number of Q-D pairs, and $\mathbb{I}(\cdot)$ is the indicator function that equals $1$ if the condition holds and $0$ otherwise.
\begin{table}[htbp]
\small
    \centering
    \begin{tabular}{ccc}
        \hline
         \textbf{Score range} & \textbf{Label} \\
        \hline
        90--100 &5 - Fully  \\
        60--90 & 4 - Highly \\
        40--60 & 3 - Moderately \\
        20--40 & 2 - Slightly \\
        0--20 & 1 - Barely\\
        -25--0& 0 - Detrimental  \\
        \hline
    \end{tabular}
    \caption{Score--label mapping.}
    \label{tab:mapping}
\end{table}
\subsection{Pair-wise Accuracy (PairACC)}
PairACC evaluates whether the ordinal relationship between the predicted relevance label for two Q-D pairs is consistent with their ground-truth relevance labels:
\begin{equation}
\begin{aligned}
&\mathrm{PairACC}
= \frac{1}{|\mathcal{P}|}
\sum_{(i,j)\in\mathcal{P}}
\mathbb{I}\Big[
(\tilde{y}_i > \tilde{y}_j \;\land\; y_i > y_j)\\
&\lor (\tilde{y}_i <\tilde{y}_j \;\land\; y_i < y_j)  \lor  (\tilde{y}_i = \tilde{y}_j \;\land\; y_i = y_j)
\Big],
\end{aligned}
\end{equation}
where $\mathcal{P}$ denotes all combinations of Q-D pairs. 
\subsection{Macro F1 (MF1)}
Macro F1 evaluates the classification performance across all relevance levels by computing the unweighted average of the F1 scores for each class:
\begin{equation}
\mathrm{MF1}
= \frac{1}{C} \sum_{c=1}^{C} \mathrm{F1}_c,
\end{equation}
where $C$ is the number of relevance classes, and $\mathrm{F1}_c$ denotes the F1 score for class $c$, defined as:
\begin{equation}
\mathrm{F1}_c
= \frac{2 \cdot \mathrm{Precision}_c \cdot \mathrm{Recall}_c}
{\mathrm{Precision}_c + \mathrm{Recall}_c}.
\end{equation}
This metric treats all classes equally and reflects the overall balance between precision and recall across the relevance scale.
\subsection{Weighted F1 (WF1)}
Weighted F1 evaluates the overall classification performance by computing the average of per-class F1 scores weighted by their support (i.e., the number of ground-truth instances in each class):
\begin{equation}
\mathrm{WF1}
= \sum_{c=1}^{C} \frac{n_c}{N} \, \mathrm{F1}_c,
\end{equation}
where $n_c$ denotes the number of instances with ground-truth label $c$ ($N = \sum_{c=1}^{C} n_c$), and $\mathrm{F1}_c$ is the F1 score for class $c$. 

Compared to macro F1, this metric places greater emphasis on classes with more samples and thus better reflects the overall performance under class imbalance.
\subsection{Spearman Correlation (Spearman)}
Spearman measures the rank-based (monotonic) correlation between the predicted relevance scores $\tilde{y}_i$ and the ground-truth labels $y_i$. It is defined as the Spearman correlation between their rank variables:
\begin{equation}
\begin{aligned}
&\mathrm{Spearman}
=\\ &\frac{ 
\sum_{i=1}^{N} (r(\tilde{y}_i) - \overline{r(\tilde{y})})(r(y_i) - \overline{r(y)})
}{
\sqrt{\sum_{i=1}^{N} (r(\tilde{y}_i) - \overline{r(\tilde{y})})^2}
\sqrt{\sum_{i=1}^{N} (r(y_i) - \overline{r(y)})^2}
},
\end{aligned}
\end{equation}
where $r(\cdot)$ denotes the rank transformation, and $\overline{r(\tilde{y})}$ and $\overline{r(y)}$ denote the mean ranks of predicted scores and ground-truth labels, respectively. This metric captures the strength and direction of the monotonic relationship between predictions and labels.

\begin{table}[t]
\centering
\small
\setlength{\tabcolsep}{4.7pt}
\begin{tabular}{c|ccc}
\hline
\textbf{Label} & \textbf{Stage-1 Train} & \textbf{Stage-2 Train} & \textbf{Evaluation} \\
\hline
0 & 5.18\%  & 1.68\%  & 3.59\%  \\
1 & 10.76\% & 16.95\% & 19.13\% \\
2 & 11.88\% & 12.86\% & 16.40\% \\
3 & 19.69\% & 29.75\% & 17.06\% \\
4 & 41.95\% & 32.40\% & 36.69\% \\
5 & 10.55\% & 6.35\%  & 7.13\%  \\
\hline
\end{tabular}
\caption{Label distribution across the Stage-1 training, Stage-2 training, and evaluation sets.}
\label{tab:label_distribution}
\end{table}

\begin{table*}[t]
\centering
\small
\setlength{\tabcolsep}{8.5pt}
\resizebox{\textwidth}{!}{
\begin{tabular}{lcccc}
\hline
\textbf{Setting} 
& \textbf{RoBERTa-large} 
& \textbf{XLM-R} 
& \textbf{DeBERTa-v3-Large} 
& \textbf{ModernBERT-large} \\
\hline

Max sequence length          & 512 & 512 & 512 & 8192\\ 
Max query length             & 198 & 198 & 198 & 2048 \\

Training epochs              & 3 & 3 & 3 & 3  \\
Batch size (per GPU)     & 8 & 16 & 16 & 16  \\

Optimizer                    & AdamW & AdamW & AdamW & AdamW \\
Learning rate                & $1 e^{-4}$ 
                              & $1 e^{-4}$ 
                              & $7 e^{-5}$ 
                              & $1 e^{-4}$ 
                               \\
LR scheduler                 & Cosine & Cosine & Linear & Cosine  \\
Weight decay                 & 0.01 & 0.01 & 0.01 & 0.01  \\
Loss function                & CE & CE & CE & CE \\
Label smoothing              & 0.1 & 0.1 & 0.1 & 0.1  \\

Distributed Training Strategy   & \multicolumn{4}{c}{DeepSpeed ZeRO Stage 2}  \\ 
\hline
\end{tabular}
}
\caption{Training configurations for different encoder-based models.}
\label{tab:encoder_training_config}
\end{table*}

\begin{table*}[t]
\centering

\resizebox{\linewidth}{!}{
\small
\setlength{\tabcolsep}{7.2pt}
\begin{tabular}{lcccccc}
\hline
\multirow{2}{*}{\textbf{Setting}} 
& \multicolumn{2}{l}{\textbf{DeepSeek-R1-Distill-Qwen-7B}} 
& \multicolumn{2}{l}{\textbf{Gemma-4-26B-A4B}} 
& \multicolumn{2}{l}{\textbf{Qwen3-30B-A3B}} \\

& {Stage-1} &  {Stage-2} 
&  {Stage-1} & {Stage-2} 
&  {Stage-1} &  {Stage-2} \\

\hline
Max sequence length &8192 & 8192&8192&8192 &8192&8192 \\
Learning rate 
& $8e^{-6}$ & $5 e^{-6}$ 
& $8e^{-6}$ & $6 e^{-6}$ 
& $8e^{-6}$ & $8 e^{-6}$ \\
Optimizer                    & AdamW & AdamW & AdamW & AdamW& AdamW & AdamW\\
LR scheduler  & Cosine & Cosine & Cosine & Cosine & Cosine & Cosine
\\
Weight decay 
& 0.1 & 0.1 
& 0.1 & 0.1 
& 0.1 & 0.1 \\
Precision &bfloat16&bfloat16&bfloat16&bfloat16&bfloat16&bfloat16\\

Batch size (per GPU)
& 1 & 1 
& 1 & 1 
& 1 & 1 \\

Training epochs &1  &1  &1  &1  &1  &1 \\
Distributed Training Strategy & \multicolumn{6}{c}{DeepSpeed ZeRO Stage 2 + CPU Offload }\\

\hline
\end{tabular}
}
\caption{Training configurations across decoder-based models and stages.}
\label{tab:decoder_training_config}
\end{table*}

\section{Dataset Details}
\label{app:dataset_details}
Our dataset adopts a $6$-point relevance scale ranging from $0$ to $5$. Table~\ref{tab:label_distribution} summarizes the label distributions for the Stage-1 training set, Stage-2 training set, and evaluation set.
The dataset covers 11 languages, with the majority consisting of English (EN, $40\%$), Chinese (ZH, $10\%$), Japanese (JA), Spanish (ES), German (DE), French (FR), and Portuguese (PT), along with several lower-resource languages. Query sampling is designed to reflect real production traffic and covers diverse query categories, including static, fresh, and location-sensitive queries, as well as person-entity and multi-intent queries. The document collection is similarly diverse, encompassing standard web documents, spam and out-of-language pages, and multimodal-heavy documents with substantial image and video content. To mitigate potential overlap and data leakage, the training, and evaluation sets are independently sampled from search logs. We further enforce deduplication across splits using the $(\text{queryID}, \text{location}, \text{language}, \text{docID})$ tuple, ensuring that the same Q-D instance under the same contextual attributes does not appear in multiple splits.

\section{Training Details}
\label{appendix:train_details}
All models were trained using identical data schemas and label definitions to ensure consistency across experiments. The primary differences across models lie in model capacity, maximum context length, and optimization hyperparameters tailored for training stability. For the MPT setup, all prompt variants are derived from a SEED prompt. We use three prompts for MPT. For IFM, we adopt masking ratio of $[0.0, 0.2, 0.5]$.

The hyperparameter configurations for encoder-based models are summarized in Table~\ref{tab:encoder_training_config}, while those for decoder-based models are presented in Table~\ref{tab:decoder_training_config}. Encoder-based models are trained using 8 NVIDIA A100 GPUs, whereas decoder-based models are trained on 16 NVIDIA A100 GPUs. All models are fine-tuned using full-parameter updates.

During training, checkpoints are saved every $10\%$ of the total training progress (save ratio = $0.1$). Rather than selecting the final checkpoint, we choose the best checkpoint based on validation set performance. Specifically, all saved checkpoints are evaluated on the validation set (not the evaluation set), and the checkpoint achieving the highest average of PointACC and PairACC, i.e., ($\mathrm{PointACC} + \mathrm{PairACC}$) / 2, is selected. This checkpoint is then used for the final evaluation on the evaluation set.

\begin{table*}[t]
\centering
\small
\begin{tabular}{llccc}
\hline
\textbf{Model} & \textbf{Metric} & \textbf{$\Delta$} & \textbf{95\% CI} & \textbf{$p$-value} \\
\hline

\multirow{5}{*}{DeepSeek-R1-Distill-Qwen-7B}
& PointACC  & 3.74  & [2.5530, 4.8519]  & $<0.001$ \\
& PairACC   & 2.29  & [1.5945, 2.9609]  & $<0.001$ \\
& MF1       & 6.46  & [5.33, 7.91]      & $<0.001$ \\
& WF1       & 10.14 & [9.04, 11.39]      & $<0.001$ \\
& Spearman  & 0.01  & [0.0019, 0.0206]   & $<0.001$ \\
\hline

\multirow{5}{*}{Gemma-4-26B-A4B}
& PointACC  & 7.30  & [6.1574, 8.5152]  & $<0.001$ \\
& PairACC   & 4.06  & [3.3369, 4.8109]  & $<0.001$ \\
& MF1       & 12.57 & [10.95, 14.31]    & $<0.001$ \\
& WF1       & 13.89 & [12.42, 14.88]    & $<0.001$ \\
& Spearman  & 0.02  & [0.0121, 0.0379]   & $<0.001$ \\
\hline

\multirow{5}{*}{Qwen3-30B-A3B}
& PointACC  & 8.15  & [6.9815, 9.2607]  & $<0.001$ \\
& PairACC   & 5.81  & [5.2037, 6.5339]  & $<0.001$ \\
& MF1       & 15.93 & [14.72, 17.22]    & $<0.001$ \\
& WF1       & 14.74 & [13.61, 15.97]    & $<0.001$ \\
& Spearman  & 0.06  & [0.0546, 0.0768]   & $<0.001$ \\

\hline
\end{tabular}
\caption{Paired bootstrap significance tests comparing each model with the GPT-5.4 baseline. For PointACC, PairACC, MF1, and WF1, $\Delta$ is reported in percentage points, while Spearman $\Delta$ is reported on its original scale.}
\label{tab:significance_test}
\end{table*}
\section{Significance Test}
\label{Sec:significance_test}
To assess statistical significance, we compare each RevLLM model against the strongest baseline, GPT-5.4, using paired bootstrap resampling with $2000$ iterations. In each iteration, evaluation instances are sampled with replacement. Table~\ref{tab:significance_test} reports the performance improvement ($\Delta$), defined as the metric difference between RevLLM and GPT-5.4, together with the corresponding $95\%$ confidence interval (CI) and two-sided bootstrap p-value. Across all model sizes and evaluation metrics, the estimated improvements are consistently positive, and all p-values are below $0.001$, indicating that the gains of RevLLM over GPT-5.4 are statistically significant.

\section{Training Objectives}
\label{Sec:Objectives}
For SFT, we use the standard cross-entropy (CE) loss to optimize the model.
The \textbf{CE} objective maximizes the likelihood of the target token given an input prompt $x$ and target label $y_t$.
\begin{equation}
\mathcal{L}_{\mathrm{CE}}
= -\mathbb{E}\Big[ \log p(y_t|x) \Big].
\end{equation} 

For preference-based optimization, we compare SimPO and AlphaPO objectives:


\textbf{SimPO} directly optimizes the model to prefer higher-quality responses without requiring an explicit reward model, where $\pi_\theta(y_t\mid x)$ denotes the policy model parameterized by $\theta$. It operates on log probabilities and introduces a margin term $\gamma$ to enforce a minimum preference gap between the chosen and rejected responses.

\begin{equation}
\begin{aligned}
\mathcal{L}_{\mathrm{SimPO}}
&= - \mathbb{E}
\Big[
\log \sigma \Big(
\beta \big(\log \pi_\theta(y_w \mid x) \\
&-\log \pi_\theta(y_l \mid x)
- \gamma
\big)
\Big)
\Big],
\end{aligned}
\end{equation}
where we choose the ground-truth score as the accepted score $y_w$, and randomly select one label from the remaining candidate labels (excluding the accepted score) as the rejected score $y_l$. 

Unlike SimPO, which directly operates on log probabilities, \textbf{AlphaPO} replaces the log reward with an $\alpha$-parameterized transformation $r_{\alpha}(y_t\mid x)=\beta \Big(\frac{1-\pi_\theta(y_t\mid x)^{-\alpha}}{\alpha}\Big)$, thereby reshaping the reward function while keeping pair weights uniform.
\begin{equation}
\begin{aligned}
&\mathcal{L}_{\mathrm{AlphaPO}}
=\\
&-
\mathbb{E}
\Big[
\log \sigma
\Big(
r_{\alpha}(y_w \mid x)
-
r_{\alpha}(y_l \mid x)
-\gamma \Big)
\Big]
\Big].
\end{aligned}
\end{equation}


\section{Additional Results} 
\label{appendix:additional_results}
In this section, we present additional studies to further justify the key design choices in the paper. Specifically, we examine: (i) a component-wise ablation study of the proposed training pipeline, analyzing the contributions of MPT, IFM, and CoT (Sec. \ref{sec:component}); (ii) why multi-prompt settings improve robustness over single-prompt configurations (Sec. \ref{Prompt_Sensitivity}); (iii) the role of IFM, particularly in industrial scenarios where document-level features such as titles or snippets may be missing (Sec. \ref{missing_features}); (iv) why two-stage training is preferred over single-stage training (Sec. \ref{remove_stage1}); (v) the role of curriculum learning, particularly in industrial scenarios where
human-annotated data is scarce and costly to obtain (Sec.~\ref{app:ablation_curriculum}); (vi) how key hyperparameters—such as the feature masking ratio (Sec. \ref{effect_IFM}) and number of prompts (Sec. \ref{promot_number})—were determined in a principled manner rather than through heuristic or arbitrary choices; and (vii) the generalization capability of RevLLM on public benchmark (Sec. \ref{sec:llm4judge}).

\begin{table*}[t]
\centering
\small
\begin{tabular}{l c c c c cc}
\hline
 \textbf{Method} & \textbf{PointACC} & \textbf{PairACC}  & \textbf{MF1} &\textbf{WF1}  &\textbf{Spearman} \\
\hline
S1-SFT
& 49.18\%
& 68.27\%
& 45.89\%
& 48.88\%
& 0.66 \\
2S-SFT  & 52.30\%  & 69.50\%   &51.53\%&  53.83\%&{0.70}\\

2S-SFT + MPT
& 53.10\%
& 69.68\%
& 51.74\%
& 54.47\% 
&0.70\\

2S-SFT + MPT + IFM
& 55.69\%
& 70.74\%
& \textbf{53.11\%}
& 56.45\%
&0.70\\

\textbf{2S-SFT + MPT + IFM + CoT}
& \textbf{57.23\%}
& \textbf{71.99\%}
& 53.02\%
& \textbf{57.47\%} 
&\textbf{0.72}\\

\hline
\end{tabular}
\begin{flushleft}
\footnotesize
*S1, Stage-1; 2S, Two-stage; IFM, incremental feature masking; MPT, multi-prompt training; CoT, chain-of-thought
\end{flushleft}
\caption{Ablation study of different training strategies on \textit{Qwen3-30B-A3B}.}
\label{tab:abs1}
\end{table*}
\subsection{Component-wise Analysis of Training Strategies}
\label{sec:component}
Table \ref{tab:abs1} presents an ablation study of different training strategies on \textit{Qwen3-30B-A3B}. We first evaluate the effect of MPT by comparing models trained with and without MPT under two-stage setting. MPT consistently improves the overall performance, suggesting that exposing the model to diverse prompt formulations enhances its robustness and generalization ability. We then investigate IFM. Adding IFM generally yields further gains over the corresponding MPT variants, indicating that IFM improves the model's roustness. Finally, we evaluate the impact of CoT-augmented training. Incorporating CoT supervision yields further improvements, suggesting that explicit reasoning signals help the model better capture complex relevance patterns and develop a stronger understanding of judgment guidelines.
Overall, all three techniques contribute positively to performance. Combining these components within the two-stage SFT framework achieves the best overall results.

\subsection{Prompt Sensitivity and Robustness}
\label{Prompt_Sensitivity}
To evaluate robustness to prompt variations, we compare stage-2 fine-tuned models trained with single-prompt and multi-prompt strategies on unseen prompts. Specifically, we evaluate both models using three prompt formulations that do not appear in the training set and compare the averaged metrics. The multi-prompt model consistently outperforms the single-prompt model across primary metrics: the single-prompt model achieves $51.40\%$ PointACC and  $68.89\%$ PairACC, while the multi-prompt model achieves $55.49\%$ and $70.66\%$ respectively. In particular, the multi-prompt approach yields an absolute gain of $+4.09\%$ on the PointACC and $+1.77\%$ on PairACC, indicating improved robustness to prompt shifts.

\subsection{Robustness to Missing Input Features}
\label{missing_features}
We conduct an ablation study by manually removing all document titles and snippets from the evaluation set. Without IFM, performance drops from $49.18\%$ PointACC and $68.27\%$ PairACC to $48.31\%$ and $67.75\%$, respectively. In contrast, models trained with IFM remain largely stable, decreasing only from $49.77\%$ PointACC and $68.50\%$ PairACC to $49.74\%$ and $68.28\%$. Overall, IFM minimizes the negative impact on PointACC from $-0.87\%$ to $-0.03\%$, and PairACC from $-0.52\%$ to $-0.22\%$, demonstrating improved robustness to missing features.

\subsection{Effect of Removing Stage-1 Training}
\label{remove_stage1}
We conduct an ablation study of removing stage-1 training by directly performing SFT on stage-2 data. In this setting, the model achieves a PointACC of $46.33\%$ and a PairACC of $66.09\%$, all of which are substantially lower than those of \textit{any} complete two-stage approach in Table \ref{tab:abs1}. This result indicates that relying solely on limited human annotations is insufficient to learn robust representations and that our two-stage training approach is necessary to achieve high-quality relevance estimation.

\subsection{Isolating the Effect of Curriculum Learning}
\label{app:ablation_curriculum}

To isolate the contribution of curriculum learning from that of the additional
training data, we train a single-stage SFT baseline on the union of the
Stage~1 and Stage~2 datasets, using \textit{Qwen3-30B-A3B} under the single-prompt setup. This baseline achieves $49.34\%$ PointACC, $68.83\%$ PairACC, $46.73\%$ MF1,
$49.91\%$ WF1, and a Spearman correlation of $0.67$. Although it has access to the
same Stage~2 human-annotated data, it improves only slightly over the Stage~1 SFT baseline in Table~\ref{tab:main_result} and remains well below our two-stage approach. The gain from our method therefore comes from the staged training schedule itself, not just from adding the human-annotated data.

\subsection{Effectiveness of IFM}
\label{effect_IFM}

To evaluate the effectiveness of IFM, we compare three settings with progressively increased masking ratios across each training epoch on stage-1. The first setting applies no masking, serving as the baseline. The second setting increases the masking ratio from $0$ to $0.2$ within an epoch. The third setting extends this setting by further increasing the masking ratio from $0$ to $0.2$ and then to $0.5$ within the same epoch. The result is summarized in Table \ref{lab:feature_masking}. We observe a clear upward trend: incremental
masking yields consistent performance gains, and the $[0, 0.2, 0.5]$ schedule improves PointACC by $+2.63\%$ and PairACC by $+0.81\%$ over the no-masking baseline. 

To determine whether these gains come from feature masking itself or from
progressively varying the masking ratio, we also evaluate a fixed-ratio
masking setting that applies a constant masking ratio of $0.2$ throughout training. As shown in Table \ref{lab:feature_masking}, this setting achieves $49.51\%$ PointACC, $68.17\%$ PairACC, $45.01\%$
MF1, $49.19\%$ WF1, and a Spearman correlation of $0.66$, however IFM outperforms it on all evaluated metrics. This suggests that the benefit of IFM goes beyond
masking alone. We hypothesize that gradually raising the masking ratio steadily reduces the information the model can rely on. This encourages it to learn more robust and generalizable relevance signals, whereas a fixed ratio
exposes it to the same level of difficulty throughout training.

\begin{table}[t]
\centering
\resizebox{1\columnwidth}{!}{
\small
\setlength{\tabcolsep}{1.8pt}
\begin{tabular}{cccccc}
\hline
 \textbf{\makecell{Masking\\ ratio}} & \textbf{PointACC} & \textbf{PairACC}&\textbf{MF1}&\textbf{WF1}  &\textbf{Spearman}\\
\hline
$[0]$ &49.18\% &68.27\% & 45.89\%& 48.88\%& 0.66\\
$[0.2]$ & 49.51\% & 68.17\% & 45.01\% & 49.19\%&0.66  \\
$[0,0.2]$& 49.77\% & 68.50\% & 45.12\%&49.23\% &\textbf{0.67}\\ 
$[0,0.2,0.5]$ & \textbf{51.81\%} & \textbf{69.08\%} & \textbf{46.89\%}&\textbf{50.86\%} & \textbf{0.67}\\  
\hline
\end{tabular}}
\caption{Comparison of feature masking ratio.}
\label{lab:feature_masking}
\end{table}

\subsection{Effect of Number of Prompts}
\label{promot_number}
We evaluate how the number of training prompts influences model performance under our current data scale on stage-1. As shown in Table \ref{lab:prompt_number}, we observe that expanding the prompt set from one to three yields a clear benefit, resulting in a $+1.43\%$ improvement of PointACC. However, adding more prompts beyond this point leads to a performance drop. We hypothesize that, given our current data coverage, simply increasing the number of training prompts does not provide additional useful supervision and may instead introduce redundant or noisy variations that hinder further gains.
\begin{table}[htbp]
\centering
\resizebox{1\columnwidth}{!}{
\small
\setlength{\tabcolsep}{1.8pt}
\begin{tabular}{cccccc}
\hline
\textbf{\# Prompts} & \textbf{PointACC} & \textbf{PairACC} &\textbf{MF1}&\textbf{WF1}  &\textbf{Spearman} \\
\hline
1   &49.18\% & \textbf{68.27\%} & \textbf{45.89\%}& 48.88\%&\textbf{0.66}\\
2  & 50.23\%  &  68.41\% &  45.84\%&49.74\% & \textbf{0.66 }\\
3  & \textbf{50.61\%} & \textbf{68.27\%} & {45.49\%}&\textbf{49.95\%}& \textbf{0.66 } \\
5   & 49.27\% & 67.65 \%& 44.77\% &49.19\% &0.65\\ 
\hline
\end{tabular}}
\caption{Comparison of the number of training prompts.}
\label{lab:prompt_number}
\end{table}

\subsection{Generalization to Public Benchmark}
\label{sec:llm4judge}
To assess the generalization of RevLLM beyond proprietary production data, we conduct zero-shot evaluation on the public LLMJudge\footnote{https://github.com/llm4eval/LLMJudge/} benchmark. Since LLMJudge uses a 0--3 relevance scale while our training data uses 0--5, we map the labels as ${0,1}\rightarrow0$, $2\rightarrow1$, $3\rightarrow2$, and ${4,5}\rightarrow3$. Considering both the metrics used in this paper and those adopted by the benchmark, we report PointACC, PairACC, MF1, WF1, and Cohen's $\kappa$. As shown in Table~\ref{tab:llmjudge}, RevLLM achieves performance comparable to GPT-5.4 in the zero-shot setting, achieving higher PointACC while remaining competitive on PairACC, MF1, WF1, and Cohen's $\kappa$. Notably, RevLLM is substantially smaller than GPT-5.4 and is evaluated without any in-domain or benchmark-specific fine-tuning. Given this setting, some regressions on individual metrics are expected. Despite these challenges, the overall results demonstrate that RevLLM learns transferable relevance assessment capabilities beyond its production data distribution. At the same time, production-specific components, such as curriculum-based training, data sampling and filtering strategies, and rich search features, cannot be fully reproduced on public benchmarks.
\begin{table}[t] 
\centering 
\small 
\setlength{\tabcolsep}{1.05pt}
\begin{tabular}{lcccccc} 
\hline
\textbf{Setting} & \textbf{PointACC} & \textbf{PairACC} & \textbf{MF1} & \textbf{WF1}  & \textbf{Cohen's }$\boldsymbol{\kappa}$ \\ 
\hline
GPT-5.4 & 45.94 & 52.90 & 42.52 & 47.52 & 0.237 \\ 
RevLLM & \textbf{48.18} & 51.94 & 41.50 & 46.30 & 0.230 \\
\hline
\end{tabular} 
\caption{Evaluation on the public LLMJudge benchmark.} 
\label{tab:llmjudge} 
\end{table}

\begin{tcolorbox}[colback=grey!5, colframe=grey!50,
coltitle=white,
fonttitle=\bfseries\small,
title=GPT-5.4 Prompt for LLMJudge,
arc=4pt, boxrule=0.6pt, left=6pt, right=6pt, top=4pt, bottom=4pt]
\small
You are a passage relevance judge. Given one query and one document, assign exactly one relevance score from \{0,1,2,3\}. Use only the query and document text. 
\\

Scoring Rubric:
\begin{itemize} \item {3 = Fully Relevant}: Directly and completely answers the query intent. \item {2 = Highly Relevant}: Strongly relevant and useful, but slightly incomplete, broader, or partially indirect. \item {1 = Related}: Topically related but weak, partial, tangential, or only somewhat useful. \item {0 = Irrelevant}: Does not meaningfully help answer the query. \end{itemize} 

Return JSON only in the exact format: {"score": <0|1|2|3>}
\label{llmjudge_prompt}
\end{tcolorbox}

\section{Deployment and Inference Acceleration}
\label{appendix:inference_acceleration}
Inference throughput is a critical bottleneck in large-scale relevance judgment due to the massive number of Q-D pairs and limited GPU resources. We improve throughput by exploiting the structural characteristics of this inference workload.

Our optimization targets steady-state offline throughput under two key constraints. First, execution must be lossless: the accelerated implementation is required to produce identical outputs to the baseline for the same inputs and decoding settings. Second, we prioritize steady-state batch throughput over per-request tail latency, as the system operates in an offline evaluation regime.

To this end, we implement a prefill-only runner based on TensorRT-LLM that eliminates unnecessary autoregressive overhead. In standard autoregressive generation, inference is decomposed into a prefill phase that processes the full prompt to initialize attention states, followed by a decode phase that iteratively generates tokens while maintaining the KV cache over multiple steps. In our workload, the judgment prompt template is fixed and the model produces only a single output token. This allows us to collapse prefill and single-token generation into a single engine execution and eliminate KV-cache management overhead by removing the multi-step decode phase.

Concretely, the customized runner directly computes next-token logits from the prompt context using the TensorRT-LLM engine, while avoiding per-step KV-cache updates and associated bookkeeping. This design improves steady-state throughput while preserving output equivalence to the baseline implementation under the same decoding settings.

\section{Discriminability Analysis}
\label{sec:Discriminability}
We conduct query-level paired significance tests comparing RevLLM with GPT-5.4 and DeBERTa-v3-large.   Table~\ref{tab:discriminability_scores} presents original-normalized scores, where each model’s score on the original ranking is normalized to $100$. Table~\ref{tab:original_normalized_results} reports the average score gaps computed from the results presented in Table~\ref{tab:discriminability_scores}. Table \ref{tab:discriminability_significance} reports statistical significance tests between RevLLM and the two baselines across different ranking perturbations. The $\Delta$ values quantify the difference between RevLLM and each baseline, with $95\%$ confidence intervals and corresponding $p$-values. All comparisons are statistically significant at $p<0.001$.
\begin{table}[htbp]
\centering
\resizebox{1\columnwidth}{!}{
\small
\begin{tabular}{lcc} \hline \textbf{Model} & \makecell{\textbf{Mean Score (Rand 1--10,}\\\textbf{ Reverse, Worst)}} & \makecell{\textbf{Original -- Mean}\\\textbf{Score}} \\ \hline DeBERTa & 95.76 & 4.24 \\ GPT-5.4 & 88.25 & 11.75 \\ RevLLM & 84.79 & 15.21 \\ \hline \end{tabular}}
\caption{The average score gap between the \textit{Original} ranking and all degraded rankings (\textit{Rand1--Rand10}, \textit{Reverse}, and \textit{Worst}).}
\label{tab:original_normalized_results}
\end{table}

\begin{table*}[htbp]
\centering
\small
\resizebox{\textwidth}{!}{
\begin{tabular}{l|cccccccccccccc}
\hline
\textbf{Model} &
\textbf{Ideal} &
\textbf{Original} &
\textbf{Rand1} &
\textbf{Rand2} &
\textbf{Rand3} &
\textbf{Rand4} &
\textbf{Rand5} &
\textbf{Rand6} &
\textbf{Rand7} &
\textbf{Rand8} &
\textbf{Rand9} &
\textbf{Rand10} &
\textbf{Reverse} &
\textbf{Worst} \\
\hline
DeBERTa & 111.22 & 100.00 & 97.81 & 97.55 & 97.48 & 97.38 & 97.09 & 97.02 & 96.97 & 96.88 & 96.82 & 96.70 & 96.55 & 80.81 \\
\hline
GPT 5.4 & 114.07 & 100.00 & 92.43 & 91.81 & 91.12 & 91.47 & 89.90 & 89.78 & 89.95 & 89.50 & 89.94 & 89.01 & 88.09 & 66.00 \\
\hline
RevLLM & 123.79 & 100.00 & 89.71 & 88.83 & 88.32 & 88.97 & 87.09 & 86.88 & 86.43 & 85.94 & 86.69 & 85.98 & 84.72 & 57.94 \\
\hline
\end{tabular}
}
\caption{Normalized query-level scores under different ranking conditions. The score for the \textit{Original} ranking is normalized to $100$, with lower scores indicating stronger sensitivity to ranking degradation.}
\label{tab:discriminability_scores}
\end{table*}

\begin{table*}[t]
\centering
\small
\begin{tabular}{lccc|ccc}
\hline
\multirow{2}{*}{\textbf{Ranking}}
& \multicolumn{3}{c|}{\textbf{RevLLM vs. GPT-5.4}}
& \multicolumn{3}{c}{\textbf{RevLLM vs. DeBERTa}} \\
& $\Delta$ & \textbf{95\% CI} & \textbf{$p$-value}
& $\Delta$ & \textbf{95\% CI} & \textbf{$p$-value} \\
\hline
Rand 1  & -2.73  & [-3.32, -2.15]  & $<0.001$ & -8.09  & [-8.54, -7.65]   & $<0.001$ \\
Rand 2  & -3.01  & [-3.56, -2.45]  & $<0.001$ & -8.72  & [-9.19, -8.25]   & $<0.001$ \\
Rand 3  & -2.80  & [-3.38, -2.22]  & $<0.001$ & -9.16  & [-9.64, -8.68]   & $<0.001$ \\
Rand 4  & -2.51  & [-3.10, -1.91]  & $<0.001$ & -8.41  & [-8.90, -7.92]   & $<0.001$ \\
Rand 5  & -2.83  & [-3.52, -2.14]  & $<0.001$ & -10.00 & [-10.62, -9.39]  & $<0.001$ \\
Rand 6  & -2.93  & [-3.63, -2.24]  & $<0.001$ & -10.14 & [-10.71, -9.58]  & $<0.001$ \\
Rand 7  & -3.54  & [-4.31, -2.76]  & $<0.001$ & -10.54 & [-11.05, -10.03] & $<0.001$ \\
Rand 8  & -3.57  & [-4.39, -2.76]  & $<0.001$ & -10.94 & [-11.47, -10.42] & $<0.001$ \\
Rand 9  & -3.27  & [-4.00, -2.53]  & $<0.001$ & -10.13 & [-10.69, -9.57]  & $<0.001$ \\
Rand 10 & -3.05  & [-3.75, -2.34]  & $<0.001$ & -10.71 & [-11.35, -10.08] & $<0.001$ \\
Reverse & -3.39  & [-4.11, -2.67]  & $<0.001$ & -11.83 & [-12.54, -11.13] & $<0.001$ \\
Worst   & -8.06  & [-8.40, -7.71]  & $<0.001$ & -22.87 & [-23.25, -22.49] & $<0.001$ \\
\hline
\end{tabular}
\caption{Statistical significance tests of RevLLM against GPT-5.4 and DeBERTa-v3-large across ranking perturbations.}
\label{tab:discriminability_significance}
\end{table*}

\end{document}